\documentclass[a4paper,12pt]{article}
\usepackage{rotating}
\usepackage{graphicx,subfig}
\usepackage{latexsym}
\usepackage{amssymb}
\usepackage{amsmath}
\usepackage{bm}
\usepackage{epstopdf}
\usepackage{titlesec}

\title{Multi-soliton solutions of the $(2+1)$-dimensional Est\'{e}vez–Prada equation }

\author{Asl{\i} Pekcan \thanks{Email: aslipekcan@hacettepe.edu.tr} \\
{\small Department of Mathematics, Faculty of Science} \\
{\small Hacettepe University, 06800 Ankara - T\"{u}rkiye}
}

\date{\nonumber}
\begin{document}
\maketitle
\date{\nonumber}
\newtheorem{thm}{Theorem}[section]
\newtheorem{Le}{Lemma}[section]
\newtheorem{rem}{Remark}[section]
\newtheorem{defi}{Definition}[section]
\newtheorem{ex}{Example}[section]
\newtheorem{pro}{Proposition}[section]
\baselineskip 17pt
\numberwithin{equation}{section}

\begin{abstract}
Soliton solutions to the $(2+1)$-dimensional Est\'evez-Prada equation
are investigated by means of the Hirota bilinear method.
A bilinear form involving three tau functions is obtained,
and exact one-, two-, three-, and four-soliton solutions
are found. Next, we obtain an $N$-soliton solution for any
positive integer $N$ by using a Cauchy matrix representation within the Sylvester
equation approach. The resulting tau functions satisfy
all three bilinear equations. Under suitable real
parameter conditions, the soliton solutions
are real and smooth everywhere and satisfy the original equation wherever $u_z\neq 0$. Some graphical examples are provided, and a
Hirota bilinear form for a $(3+1)$-dimensional generalization of the Est\'evez-Prada equation is derived.\\

\end{abstract}

\section{Introduction}

The $(2+1)$-dimensional Est\'{e}vez–Prada equation
\begin{equation}\label{estevez}
\Big(u_{xxz}-\frac{3}{4}\frac{u_{xz}^2}{u_z}+3u_xu_z    \Big)_x=u_{yz},\quad u_z\neq 0.
\end{equation}
was first introduced and analyzed by using the singular manifold method in \cite{Estevez2005}. There the motivation was the search for integrable extensions of peakon equations. Est\'{e}vez and Prada examined its Painlev\'{e} property, derived a Lax pair, and constructed Darboux transformations. They also studied several $(1+1)$-dimensional reductions of the equation (\ref{estevez}), showing connections with the modified Korteweg–de Vries (mKdV) equation and an Ermakov–Pinney system \cite{Hone1999} which is related to the Degasperis-Procesi equation via a reciprocal transformation \cite{HoneWang2003}.

The equation (\ref{estevez}) is also related to earlier studies of higher dimensional integrable equations. It is a modified version of the generalized Hirota-Satsuma equation \cite{Boiti1986}, \cite{EstevezLeble1995}.

More recently, a $(3+1)$-dimensional extension of the Est\'{e}vez–Prada equation
\begin{equation}\label{3+1estevez}
u_{zz}+\Big(u_{xxz}-\frac{3}{4}\frac{u_{xz}^2}{u_z}+3u_xu_z    \Big)_x+\alpha u_{xz}+\beta u_{yz}+\gamma u_{zt}=0,\, \alpha, \beta, \gamma \in \mathbb{R}
\end{equation}
has been the subject of several studies. Wazwaz \cite{Wazwaz2025} investigated its Painlev\'{e} integrability and derived one-soliton and traveling wave solutions, including  periodic, kink, singular, and rational solutions. In \cite{Dwivedi2026}, Dwivedi et al. applied the extended Jacobi elliptic function expansion method to construct solution families and their trigonometric and hyperbolic limits. Datta et al. \cite{Datta2026} used the modified extended direct algebraic method to obtain traveling wave solutions in terms of trigonometric, hyperbolic, rational, and exponential functions, and they also gave a Painlev\'{e} analysis. A review of the literature on the $(2+1)$- and $(3+1)$-dimensional Est\'{e}vez–Prada equations was presented by Huang \cite{Huang2026}.

Motivated by these developments, in the present work we return to the original $(2+1)$-dimensional Est\'{e}vez–Prada equation (\ref{estevez})  and study its solutions through the Hirota bilinear method. We derive a Hirota bilinear form of this equation and also present the corresponding bilinear form of the $(3+1)$-dimensional version of it.  We construct explicit soliton solutions for $N=1, 2, 3, 4$. We give particular examples for these solutions and plot the resulting solutions. Following the Sylvester equation approach of  Xu et al. \cite{Xu}, we also show that the Est\'{e}vez–Prada equation (\ref{estevez}) has an $N$-soliton solution using a Cauchy matrix representation.

\section{Application of the Hirota method}

In this section, we derive a Hirota bilinear form  and one-, two-, three-, and four-soliton solutions of the  $(2+1)$-dimensional Est\'{e}vez–Prada equation (\ref{estevez}).

We restrict our attention to real-valued solutions with $u_z<0$ and introduce a real-valued function $p=p(x,y,z)$ satisfying $u_z+p^2=0$. Since $u_z<0$, we have $p\neq 0$. Substituting $u_z=-p^2$ into (\ref{estevez}) and dividing it by $-2p$, we obtain the following system:
\begin{align}
&u_z+p^2=0,\label{est1}\\
&-p_y+p_{xxx}+\frac{3}{2}pu_{xx}+3p_xu_x=0.\label{est2}
\end{align}
Let
\begin{equation}\label{biltran}
u=-\rho^2z+(\ln f)_x,
\end{equation}
where $\rho$ is a nonzero real constant and $f=f(x,y,z)>0$. In addition to that we also set $\displaystyle p=\frac{g}{f}$. This yields
$\displaystyle u_z=-p^2=-\frac{g^2}{f^2}$. Here, we shall use the Hirota $D$-operator \cite{Hirota2004} defined by
\begin{equation}
D_x^mD_y^nD_z^l\{a\cdot b\}=(\partial_x-\partial_{x'})^m(\partial_y-\partial_{y'})^n(\partial_z-\partial_{z'})^l\, a(x,y,z)b(x',y',z')\Big|_{(x',y',z')=(x,y,z)}.
\end{equation}
Now, define an auxiliary function $h$ by $D_x^2\{g\cdot f\}=hf$. Observing
\begin{align}
&p_{xxx}+6u_xp_x=\frac{D_x^3\{g\cdot f\}}{f^2},\\
&p_{xx}+2pu_x=\frac{D_x^2\{g\cdot f\}}{f^2}=\frac{h}{f},\\
&(p_{xx}+2pu_x)_x=\Big(\frac{h}{f}\Big)_x=\frac{D_x\{h\cdot f\}}{f^2},\\
&p_y=\Big(\frac{g}{f}\Big)_y=\frac{D_y\{g\cdot f \}}{f^2},
\end{align}
we find Hirota bilinear form of the system (\ref{est1})-(\ref{est2}) that is the $(2+1)$-dimensional Est\'{e}vez–Prada equation  (\ref{estevez}) with three tau functions $f$, $g$, and $h$ as
\begin{align}
&(D_x^3-4D_y)\{g\cdot f\}+3D_x\{h\cdot f\}=0,\label{Hirotaa}\\
&(D_xD_z-2\rho^2)\{f\cdot f\}+2g^2=0,\label{Hirotab}\\
&D_x^2\{g\cdot f\}=hf.\label{Hirotac}
\end{align}

\noindent \textbf{Remark.} Similarly, one can derive a Hirota bilinear form of the $(3+1)$-dimensional Est\'{e}vez–Prada equation (\ref{3+1estevez}) as
\begin{align}
&(D_x^3+4D_z+4\alpha D_x+4\beta D_y+4\gamma D_t)\{g\cdot f\}+3D_x\{h\cdot f\}=0,\\
&(D_xD_z-2\rho^2)\{f\cdot f\}+2g^2=0,\\
&D_x^2\{g\cdot f\}=hf,
\end{align}
with the same bilinearizing transformation (\ref{biltran}) with $f=f(x,y,z,t)$. Here, the other tau functions $g$ and $h$ also depend on $(x,y,z,t)$, $p=\frac{g}{f}$, and $u_z\neq 0$.

In the following parts we shall derive one-, two-, three-, and four-soliton solutions of the $(2+1)$-dimensional Est\'{e}vez–Prada equation  (\ref{estevez}).
We shall also give some particular examples of solutions and illustrate them graphically. The plotted solutions are smooth for all finite $(x,y,z)$ and
they satisfy (\ref{estevez}) on the domain $D$ defined in (\ref{domain}), where $u_z\neq 0$.

\subsection{One-soliton solution of the $(2+1)$-dimensional  Est\'{e}vez–Prada equation}

To obtain one-soliton solution of the equation (\ref{estevez}) we take
\begin{equation}
f=1+\varepsilon f_1,\quad g=g_0+\varepsilon g_1,\quad h=h_0+\varepsilon h_1,
\end{equation}
where $f_1=e^{\theta}$, $\theta=kx+ly+\omega z+\delta$ for $k, l, \omega, \delta$ constants. Inserting the above expansions into the Hirota bilinear
form (\ref{Hirotaa})-(\ref{Hirotac}) and analyzing the coefficients of the powers of $\varepsilon$, we obtain
\begin{equation}\displaystyle
h_0=h_1=0,\quad \omega=\frac{4\rho^2}{k},\quad l=\frac{k^3}{4},\quad g_0=\pm \rho.
\end{equation}

Pick $g_0=\rho$. Hence $g_1=-\rho e^{\theta}$. Without loss of generality, take $\varepsilon=1$. Therefore we have
\begin{equation}
f=1+e^{\theta},\quad g=\rho(1-e^{\theta}),\quad h=0.
\end{equation}

\noindent Using the bilinearizing transformation (\ref{biltran}) we obtain one-soliton solution of the $(2+1)$-dimensional Est\'{e}vez–Prada equation (\ref{estevez}) as
\begin{equation}\label{1SSu}\displaystyle
u=-\rho^2 z+\frac{k}{2}e^{\frac{\theta}{2}}\mathrm{sech}\Big(\frac{\theta}{2}\Big),\quad  \theta=kx+\frac{k^3}{4}y+\frac{4\rho^2}{k}z+\delta.
\end{equation}

\noindent For real parameters $k,\rho,\delta$ with $k\rho\neq 0$,
the solution is a real and nonsingular solution wherever $\displaystyle  u_z=-\rho^2\tanh^2\Big(\frac{\theta}{2}\Big)\neq 0$
that is $\theta\neq 0$. Let us give a particular example.\\

\noindent \textbf{Example 1.} Take the parameters of the solution (\ref{1SSu}) as $\rho=2$, $k=1$, $\delta=3$ giving
\begin{equation}\displaystyle
u=-4z+\frac{1}{2}e^{\frac{1}{2}x+\frac{1}{8}y+8z+\frac{3}{2}}\mathrm{sech}\Big(\frac{1}{2}x+\frac{1}{8}y+8z+\frac{3}{2}\Big).
\end{equation}

\noindent The graphs of the above solution at $y=0$ and $z=0$ are given in Figure 1(a) and 1(b), respectively. Figure 1(a) represents a kink-type wave on the linear background $-4z$. In Figure 1(b), there is a kink-type wave profile which smoothly connects two asymptotic values $u=0$ and $u=1$ as $x$ increases for fixed $y$.

\begin{figure}[h!]
\centering
\subfloat[]{\includegraphics[height=0.34\textwidth]{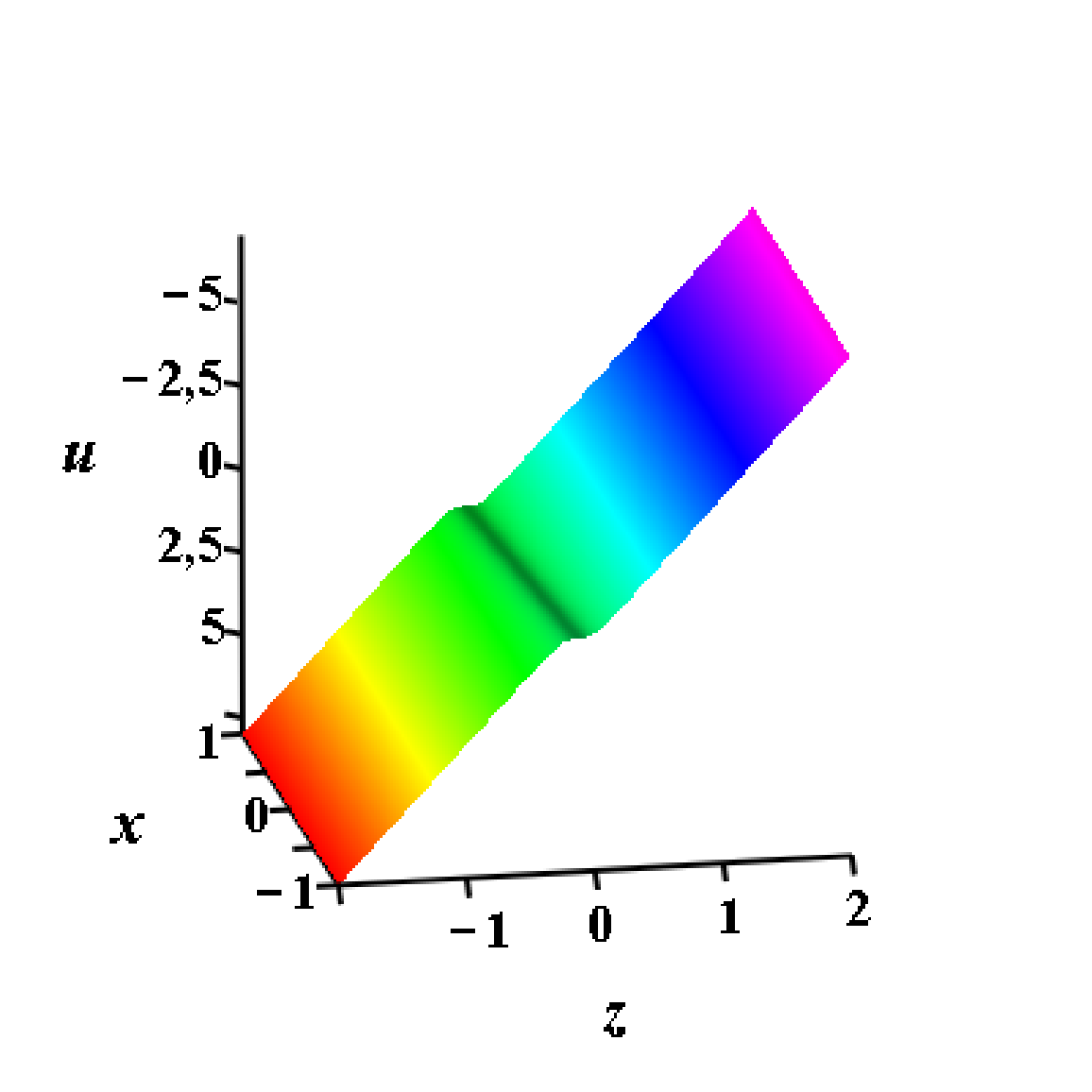}}\hspace{1.5cm}
\subfloat[]{\includegraphics[height=0.34\textwidth]{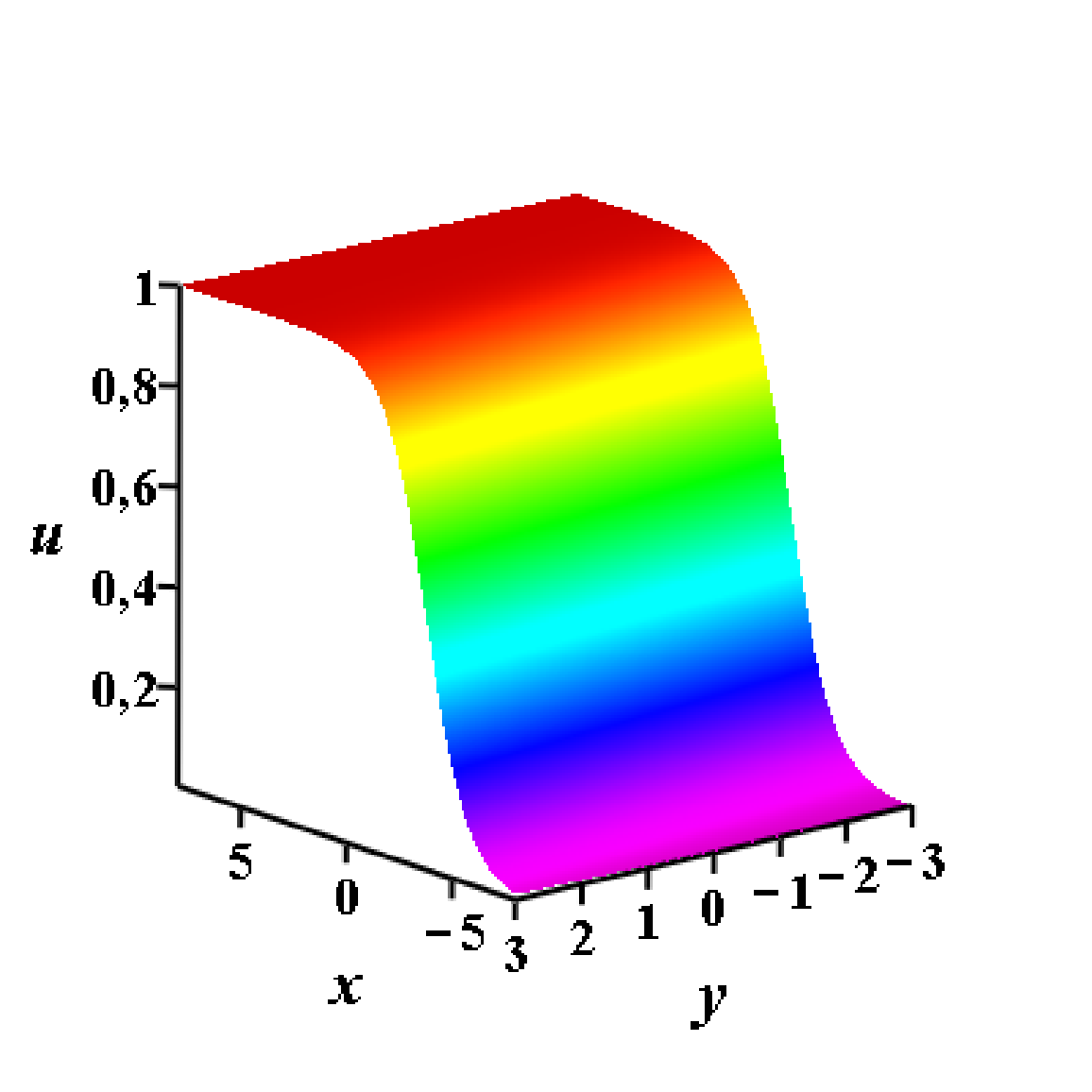}}
\caption{One-soliton solution (\ref{1SSu}) of the equation (\ref{estevez}) for $\rho=2$, $k=1$, $\delta=3$ at (a) $y=0$, (b) $z=0$.}
\end{figure}

\subsection{Two-soliton solution of the $(2+1)$-dimensional  Est\'{e}vez–Prada equation}

Consider the following expansion
\begin{equation}\label{2SSexp}
f=1+\varepsilon f_1+\varepsilon^2 f_2,\quad g=g_0+\varepsilon g_1+\varepsilon^2 g_2,\quad h=h_0+\varepsilon h_1+\varepsilon^2 h_2,
\end{equation}

\noindent with $f_1=e^{\theta_1}+e^{\theta_2}$, $\theta_i=k_ix+l_iy+\omega_iz+\delta_i$, $i=1, 2$ to derive two-soliton solution of the equation (\ref{estevez}).
Using (\ref{2SSexp}) in (\ref{Hirotaa})-(\ref{Hirotac}) and making the coefficients of $\varepsilon^n$, $n=0, 1,2,3,4$ vanish, we obtain
\begin{align}
&f=1+\varepsilon (e^{\theta_1}+e^{\theta_2})+\varepsilon^2 A_{12}e^{\theta_1+\theta_2},\\
&g=\rho(1-\varepsilon (e^{\theta_1}+e^{\theta_2})+\varepsilon^2 A_{12}e^{\theta_1+\theta_2}),\\
&h=0.
\end{align}

Taking $\varepsilon=1$, we obtain two-soliton solution of  Est\'{e}vez–Prada equation (\ref{estevez}) as
\begin{equation}\label{2SSu}\displaystyle
u=-\rho^2 z+\frac{k_1e^{\theta_1}+k_2e^{\theta_2}+A_{12}(k_1+k_2)e^{\theta_1+\theta_2}}{1+e^{\theta_1}+e^{\theta_2}+A_{12}e^{\theta_1+\theta_2}},
\end{equation}
where $\displaystyle  \theta_i=k_ix+\frac{k_i^3}{4}y+\frac{4\rho^2}{k_i}z+\delta_i$, $i=1, 2$, and $\displaystyle A_{12}=\frac{(k_1-k_2)^2}{(k_1+k_2)^2}$.

\noindent For real parameters $\rho$, $k_1$, $k_2$, $\delta_1$, $\delta_2$ satisfying
$\rho k_1k_2\neq0$ and $k_1\neq\pm k_2$, we have $A_{12}>0$. Hence
\begin{equation}
f=1+e^{\theta_1}+e^{\theta_2}+A_{12}e^{\theta_1+\theta_2}>0
\end{equation}

\noindent for all $(x,y,z)\in\mathbb{R}^3$, so the two-soliton solution (\ref{2SSu})
is a real and nonsingular solution wherever $\displaystyle u_z=-\frac{g^2}{f^2}=-\rho^2 \Big( \frac{1-e^{\theta_1}-e^{\theta_2}+A_{12}e^{\theta_1+\theta_2}}
{1+e^{\theta_1}+e^{\theta_2}+A_{12}e^{\theta_1+\theta_2}} \Big)^2  \neq 0$. Consider the following example.\\

\noindent \textbf{Example 2.} Choose the parameters of the solution (\ref{2SSu}) as $\rho=2$, $k_1=1$, $k_2=2$, $\delta_1=-2$, $\delta_2=3$ giving
\begin{equation}\displaystyle
u=-4z+\frac{e^{x+\frac{1}{4}y+16z-2}+2e^{2x+2y+8z+3}+\frac{1}{3}e^{3x+\frac{9}{4}y+24z+1}}{1+e^{x+\frac{1}{4}y+16z-2}+e^{2x+2y+8z+3}+\frac{1}{9}e^{3x+\frac{9}{4}y+24z+1}}.
\end{equation}

The graphs of the above solution at $y=0$ and $z=0$ are given in Figure 2(a) and 2(b), respectively. Two-soliton solution shows the presence of two interacting kinks. The linear background $-4z$ exists in Figure 2(a), whereas Figure 2(b) depicts a smooth stepped profile where $u=0$ as $x \rightarrow -\infty$ and $u=3$ as $x \rightarrow \infty$ for a fixed value of $y$.

\begin{figure}[h!]
\centering
\subfloat[]{\includegraphics[height=0.34\textwidth]{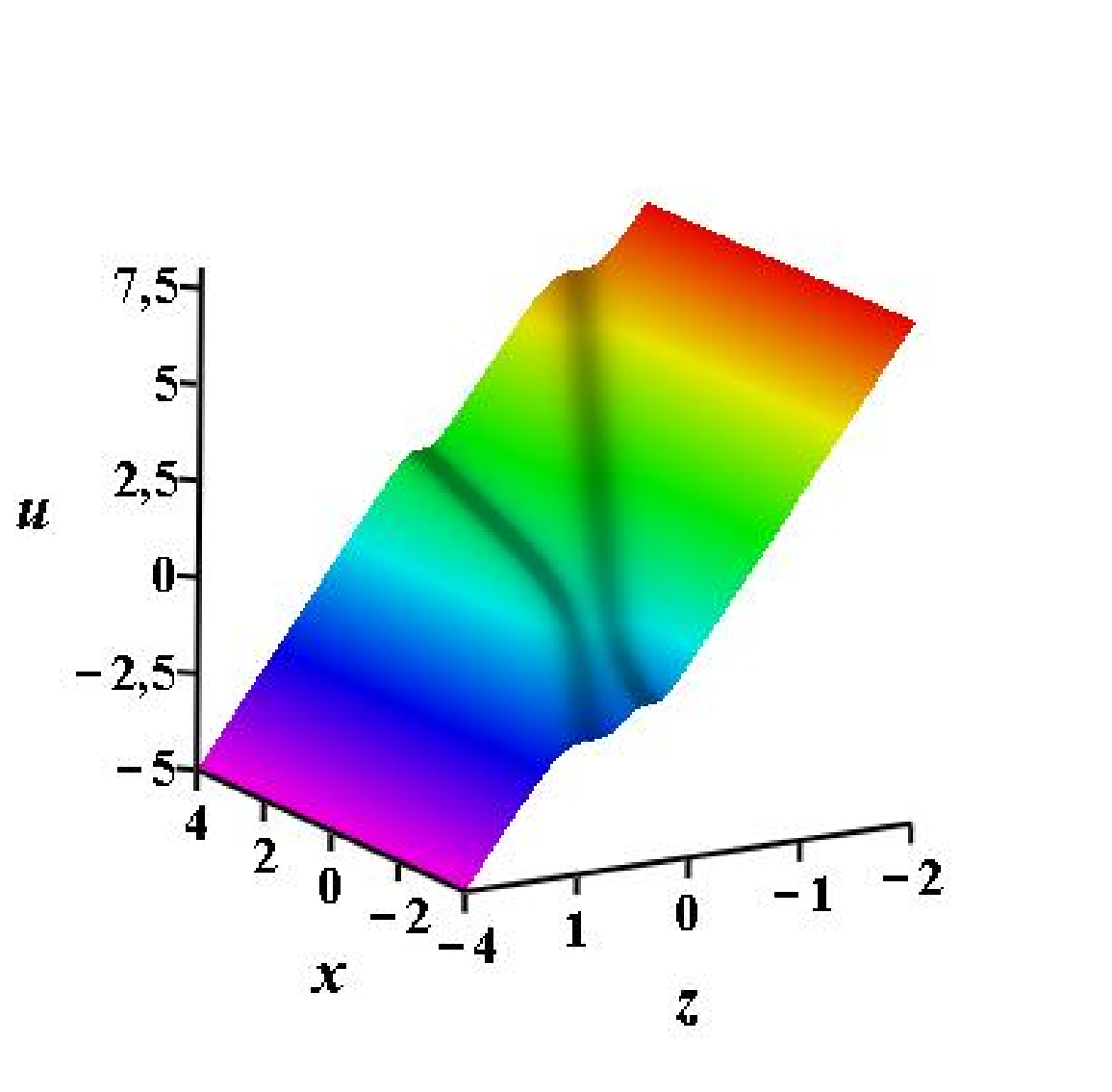}}\hspace{1.5cm}
\subfloat[]{\includegraphics[height=0.34\textwidth]{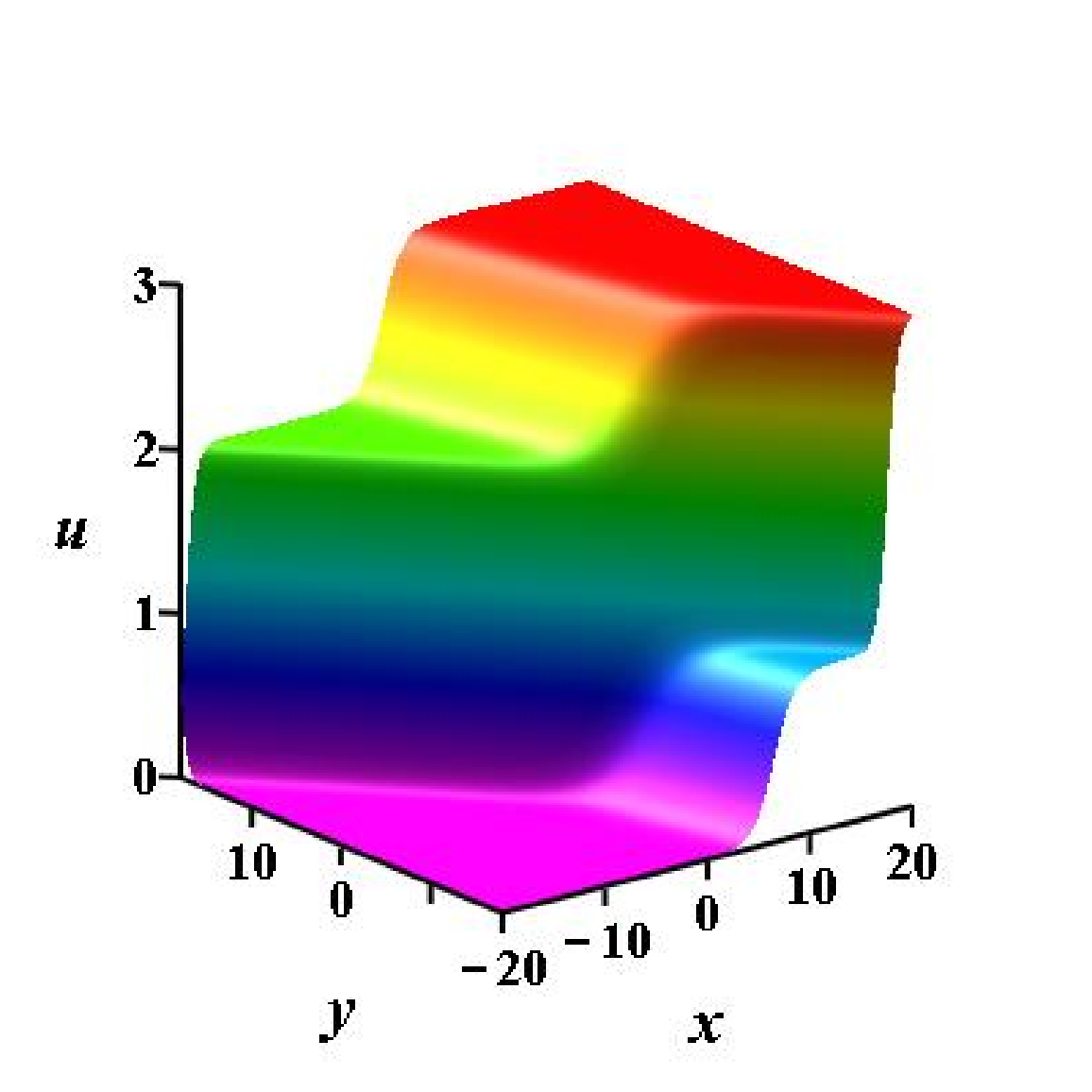}}
\caption{Two-soliton solution (\ref{2SSu}) of the equation (\ref{estevez}) for $\rho=2$, $k_1=1$, $k_2=2$, $\delta_1=-2$, $\delta_2=3$ at (a) $y=0$, (b) $z=0$.}
\end{figure}

\subsection{Three-soliton solution of the $(2+1)$-dimensional  Est\'{e}vez–Prada equation}

To derive a three-soliton solution of the equation (\ref{estevez}),
we consider the expansion
\begin{equation}\label{3SSexp}
\begin{aligned}
f&=1+\varepsilon f_1+\varepsilon^2 f_2+\varepsilon^3 f_3,\\
g&=g_0+\varepsilon g_1+\varepsilon^2 g_2+\varepsilon^3 g_3,\\
h&=h_0+\varepsilon h_1+\varepsilon^2 h_2+\varepsilon^3 h_3,
\end{aligned}
\end{equation}

\noindent with
\begin{equation}
f_1=e^{\theta_1}+e^{\theta_2}+e^{\theta_3},
\quad
\theta_i=k_ix+l_iy+\omega_iz+\delta_i,
\quad i=1,2,3.
\end{equation}

\noindent We choose the same constant background as in the one- and
two-soliton cases, i.e., $g_0=\rho$ and $h_0=0$.
Substituting (\ref{3SSexp}) into
(\ref{Hirotaa})-(\ref{Hirotac}) and setting the coefficients
of $\varepsilon^n$, $n=0,1,\ldots,6$, equal to zero, we obtain

\begin{align}
f=&1+\varepsilon
\left(e^{\theta_1}+e^{\theta_2}+e^{\theta_3}\right)+\varepsilon^2\left(
A_{12}e^{\theta_1+\theta_2}
+A_{13}e^{\theta_1+\theta_3}
+A_{23}e^{\theta_2+\theta_3}\right)
\nonumber\\&+\varepsilon^3 A_{12}A_{13}A_{23}
e^{\theta_1+\theta_2+\theta_3},\\
g=&\rho\Big(1-\varepsilon
\left(e^{\theta_1}+e^{\theta_2}+e^{\theta_3}\right)
+\varepsilon^2\left(
A_{12}e^{\theta_1+\theta_2}
+A_{13}e^{\theta_1+\theta_3}
+A_{23}e^{\theta_2+\theta_3}\right)\nonumber\\&-\varepsilon^3 A_{12}A_{13}A_{23}
e^{\theta_1+\theta_2+\theta_3}\Big),\\
h=&0,
\end{align}

where

\begin{equation}
\theta_i=k_ix+\frac{k_i^3}{4}y
+\frac{4\rho^2}{k_i}z+\delta_i,
\quad i=1,2,3,\quad A_{ij}=\frac{(k_i-k_j)^2}{(k_i+k_j)^2},
\quad 1\leq i<j\leq3.
\end{equation}

Taking $\varepsilon=1$ and using
$u=-\rho^2z+(\ln f)_x$, we obtain the three-soliton solution
of the equation (\ref{estevez}):

\begin{equation}\label{3SSu}
u=-\rho^2z+
\frac{
\displaystyle
\sum_{i=1}^{3}k_i e^{\theta_i}
+\sum_{1\leq i<j\leq3}
A_{ij}(k_i+k_j)e^{\theta_i+\theta_j}
+A_{12}A_{13}A_{23}(k_1+k_2+k_3)
e^{\theta_1+\theta_2+\theta_3}
}{
\displaystyle
1+\sum_{i=1}^{3}e^{\theta_i}
+\sum_{1\leq i<j\leq3}
A_{ij}e^{\theta_i+\theta_j}
+A_{12}A_{13}A_{23}
e^{\theta_1+\theta_2+\theta_3}
}.
\end{equation}
Here, $k_i\neq 0$ and $k_i+k_j\neq 0$ for $i\neq j$.\\

For real parameters satisfying $k_i\neq0$ ($i=1,2,3$) and
$k_i+k_j\neq0$ ($1\leq i<j\leq3$), the three-soliton solution (\ref{3SSu})
is a real and nonsingular solution of the equation (\ref{estevez}) wherever
$\displaystyle u_z=-\Big(\frac{g}{f}\Big)^2 \neq 0$ that is $ g \neq 0$.\\

\noindent \textbf{Example 3.} Pick the parameters of the solution (\ref{3SSu}) as $\rho=2$, $k_1=1$, $k_2=2$, $k_3=3$, $\delta_1=1$, $\delta_2=0$, $\delta_3=-1$ giving
\begin{equation}\displaystyle
u=-4z+\frac{W(x,y,z)}{V(x,y,z)},
\end{equation}
where

\begin{align}
&W(x,y,z)=e^{x+\frac{1}{4}y+16z+1}+2e^{2x+2y+8z}+3e^{3x+\frac{27}{4}y+\frac{16}{3}z-1}+\frac{1}{3}e^{3x+\frac{9}{4}y+24z+1}+e^{4x+7y+\frac{64}{3}z}\nonumber\\
&+\frac{1}{5}e^{5x+\frac{35}{4}y+\frac{40}{3}z-1}+\frac{1}{150}e^{6x+9y+\frac{88}{3}z},\\
&V(x,y,z)=1+e^{x+\frac{1}{4}y+16z+1}+e^{2x+2y+8z}+e^{3x+\frac{27}{4}y+\frac{16}{3}z-1}+\frac{1}{9}e^{3x+\frac{9}{4}y+24z+1}+\frac{1}{4}e^{4x+7y+\frac{64}{3}z}\nonumber\\
&+\frac{1}{25}e^{5x+\frac{35}{4}y+\frac{40}{3}z-1}+\frac{1}{900}e^{6x+9y+\frac{88}{3}z}.
\end{align}

\noindent The graphs of the above solution at $y=0$ and $z=0$ are given in Figure 3(a) and 3(b), respectively. Three-soliton solution shows transitions with a kink-type nature. Figure 3(a) has a linear background of $-4z$. In Figure 3(b), when $z=0$, the solution tends to $u=0$ as $x \rightarrow -\infty$ and $u=6$ as $x \rightarrow \infty$ for fixed $y$.
\newpage
\begin{figure}[h!]
\centering
\subfloat[]{\includegraphics[height=0.34\textwidth]{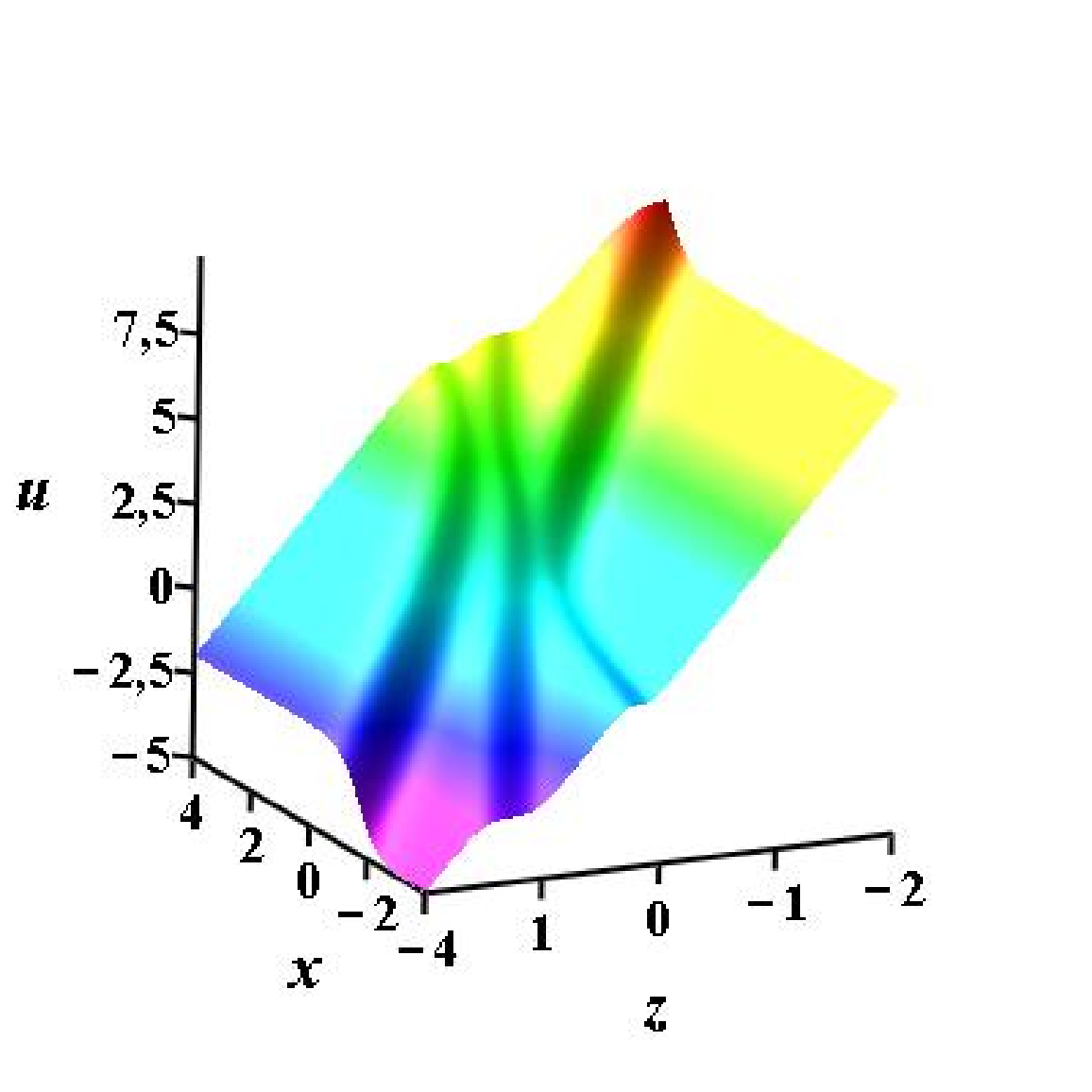}}\hspace{1.5cm}
\subfloat[]{\includegraphics[height=0.34\textwidth]{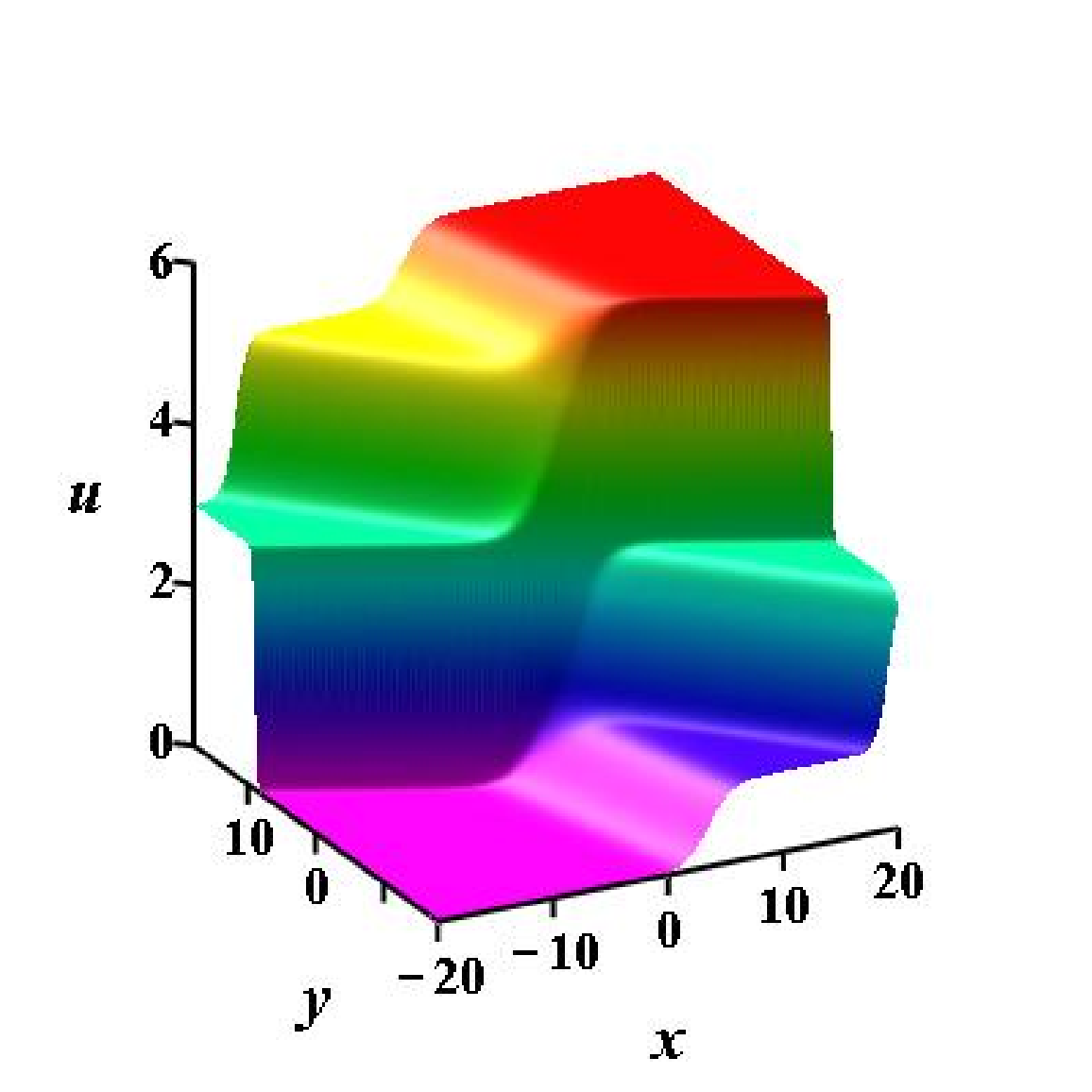}}
\caption{Three-soliton solution (\ref{3SSu}) of the equation (\ref{estevez}) for $\rho=2$, $k_1=1$, $k_2=2$, $k_3=3$, $\delta_1=1$, $\delta_2=0$, $\delta_3=-1$ at (a) $y=0$, (b) $z=0$.}
\end{figure}

\subsection{Four-soliton solution of the $(2+1)$-dimensional  Est\'{e}vez–Prada equation}

To derive a four-soliton solution of the (2+1)-dimensional Est\'{e}vez–Prada equation (\ref{estevez}),
we consider the expansion
\begin{equation}\label{4SSexp}
\begin{aligned}
f&=1+\varepsilon f_1+\varepsilon^2f_2
+\varepsilon^3f_3+\varepsilon^4f_4,\\
g&=\rho+\varepsilon g_1+\varepsilon^2g_2
+\varepsilon^3g_3+\varepsilon^4g_4,\\
h&=\varepsilon h_1+\varepsilon^2h_2
+\varepsilon^3h_3+\varepsilon^4h_4,
\end{aligned}
\end{equation}
with
\begin{equation}
f_1=\sum_{i=1}^{4}e^{\theta_i},
\quad
\theta_i=k_ix+l_iy+\omega_iz+\delta_i,
\quad i=1,2,3,4.
\end{equation}
Substituting (\ref{4SSexp}) into
(\ref{Hirotaa})-(\ref{Hirotac}) and setting the coefficients
of $\varepsilon^n$, $n=0,1,\ldots,8$, equal to zero, we obtain
\begin{align}
f=&1+\varepsilon\sum_{i=1}^{4}e^{\theta_i}
+\varepsilon^2\sum_{1\leq i<j\leq4}
A_{ij}e^{\theta_i+\theta_j}
+\varepsilon^3\sum_{1\leq i<j<r\leq4}
A_{ij}A_{ir}A_{jr}e^{\theta_i+\theta_j+\theta_r}
\nonumber\\
&+\varepsilon^4
A_{12}A_{13}A_{14}A_{23}A_{24}A_{34}
e^{\theta_1+\theta_2+\theta_3+\theta_4},\\
g=&\rho\left[
1-\varepsilon\sum_{i=1}^{4}e^{\theta_i}
+\varepsilon^2\sum_{1\leq i<j\leq4}
A_{ij}e^{\theta_i+\theta_j}\right.
\left.\quad
-\varepsilon^3\sum_{1\leq i<j<r\leq4}
A_{ij}A_{ir}A_{jr}e^{\theta_i+\theta_j+\theta_r}\right.
\nonumber\\
&\left.\quad
+\varepsilon^4
A_{12}A_{13}A_{14}A_{23}A_{24}A_{34}
e^{\theta_1+\theta_2+\theta_3+\theta_4}
\right],\\
h={}&0,
\end{align}
where
\begin{equation}\label{4SSparameters}
\theta_i=k_ix+\frac{k_i^3}{4}y
+\frac{4\rho^2}{k_i}z+\delta_i,
\qquad
A_{ij}=\frac{(k_i-k_j)^2}{(k_i+k_j)^2}.
\end{equation}
Here, $k_i\neq 0$ and $k_i+k_j\neq 0$ for $i\neq j$.
All coefficients of $\varepsilon^n$, $n=0, 1, \ldots, 8$,
in the three bilinear equations have been checked to vanish
by using Maple.

Setting $\varepsilon=1$, the corresponding four-soliton solution of the
equation (\ref{estevez}) is
\begin{align}\label{4SSu}
u=-\rho^2z+\frac{1}{f}\Bigg[
&\sum_{i=1}^{4}k_i e^{\theta_i}
+\sum_{1\leq i<j\leq4}
A_{ij}(k_i+k_j)e^{\theta_i+\theta_j}\nonumber\\
&+\sum_{1\leq i<j<r\leq4}
A_{ij}A_{ir}A_{jr}(k_i+k_j+k_r)
e^{\theta_i+\theta_j+\theta_r}\nonumber\\
&+A_{12}A_{13}A_{14}A_{23}A_{24}A_{34}
(k_1+k_2+k_3+k_4)
e^{\theta_1+\theta_2+\theta_3+\theta_4}
\Bigg].
\end{align}
Similar to one-, two-, and three-soliton solutions, the expression (\ref{4SSu}) for four-soliton solution
is a real and smooth  solution on $\mathrm{R}^3$ and satisfies the equation (\ref{estevez}) for real parameters satisfying $k_i\neq 0$ ($i=1,2,3,4$) and
$k_i+k_j\neq0$ ($1\leq i<j\leq 4$), wherever $u_z\neq 0$.\\

\noindent \textbf{Example 4.} Take the parameters of the solution (\ref{4SSu}) as $\rho=2$, $k_1=1$, $k_2=2$, $k_3=3$, $k_4=\frac{1}{2}$, $\delta_1=1$, $\delta_2=0$, $\delta_3=-1$, $\delta_4=3$ giving
\begin{equation}\displaystyle
u=-4z+\frac{W(x,y,z)}{V(x,y,z)},
\end{equation}
where
\begin{align}
&W(x,y,z)=
e^{x+\frac14 y+16z+1}
+2e^{2x+2y+8z}
+3e^{3x+\frac{27}{4}y+\frac{16}{3}z-1}
+\frac12 e^{\frac12 x+\frac{1}{32}y+32z+3}+\frac13 e^{3x+\frac94 y+24z+1}
\nonumber\\
&+e^{4x+7y+\frac{64}{3}z}
+\frac16 e^{\frac32 x+\frac{9}{32}y+48z+4}
+\frac15 e^{5x+\frac{35}{4}y+\frac{40}{3}z-1}
+\frac{9}{10}e^{\frac52 x+\frac{65}{32}y+40z+3}
+\frac{25}{14}e^{\frac72 x+\frac{217}{32}y+\frac{112}{3}z+2}
\nonumber\\
&+\frac{1}{150}e^{6x+9y+\frac{88}{3}z}
+\frac{7}{450}e^{\frac72 x+\frac{73}{32}y+56z+4}
+\frac{25}{392}e^{\frac92 x+\frac{225}{32}y+\frac{160}{3}z+3}
+\frac{99}{2450}e^{\frac{11}{2}x+\frac{281}{32}y+\frac{136}{3}z+2}
\nonumber\\
&+\frac{13}{88200}e^{\frac{13}{2}x+\frac{289}{32}y+\frac{184}{3}z+3},
\\
&V(x,y,z)=
1+e^{x+\frac14 y+16z+1}
+e^{2x+2y+8z}
+e^{3x+\frac{27}{4}y+\frac{16}{3}z-1}
+e^{\frac12 x+\frac{1}{32}y+32z+3}
+\frac19 e^{3x+\frac94 y+24z+1}
\nonumber\\
&+\frac14 e^{4x+7y+\frac{64}{3}z}
+\frac19 e^{\frac32 x+\frac{9}{32}y+48z+4}
+\frac{1}{25}e^{5x+\frac{35}{4}y+\frac{40}{3}z-1}
+\frac{9}{25}e^{\frac52 x+\frac{65}{32}y+40z+3}
+\frac{25}{49}e^{\frac72 x+\frac{217}{32}y+\frac{112}{3}z+2}
\nonumber\\
&+\frac{1}{900}e^{6x+9y+\frac{88}{3}z}
+\frac{1}{225}e^{\frac72 x+\frac{73}{32}y+56z+4}
+\frac{25}{1764}e^{\frac92 x+\frac{225}{32}y+\frac{160}{3}z+3}
+\frac{9}{1225}e^{\frac{11}{2}x+\frac{281}{32}y+\frac{136}{3}z+2}
\nonumber\\
&+\frac{1}{44100}e^{\frac{13}{2}x+\frac{289}{32}y+\frac{184}{3}z+3}.
\end{align}
The graphs of the above solution at $y=0$ and $z=0$ are given in Figure 4(a) and 4(b), respectively. The four-soliton solution also exhibits kink-type transitions. Figure 4(a) includes the linear background $-4z$. In Figure 4(b), where $z=0$, the solution approaches $u=0$ as $x \rightarrow -\infty$ and $\displaystyle u=\frac{13}{2}$ as $x \rightarrow \infty$, for fixed $y$.
\newpage
\begin{figure}[h!]
\centering
\subfloat[]{\includegraphics[height=0.34\textwidth]{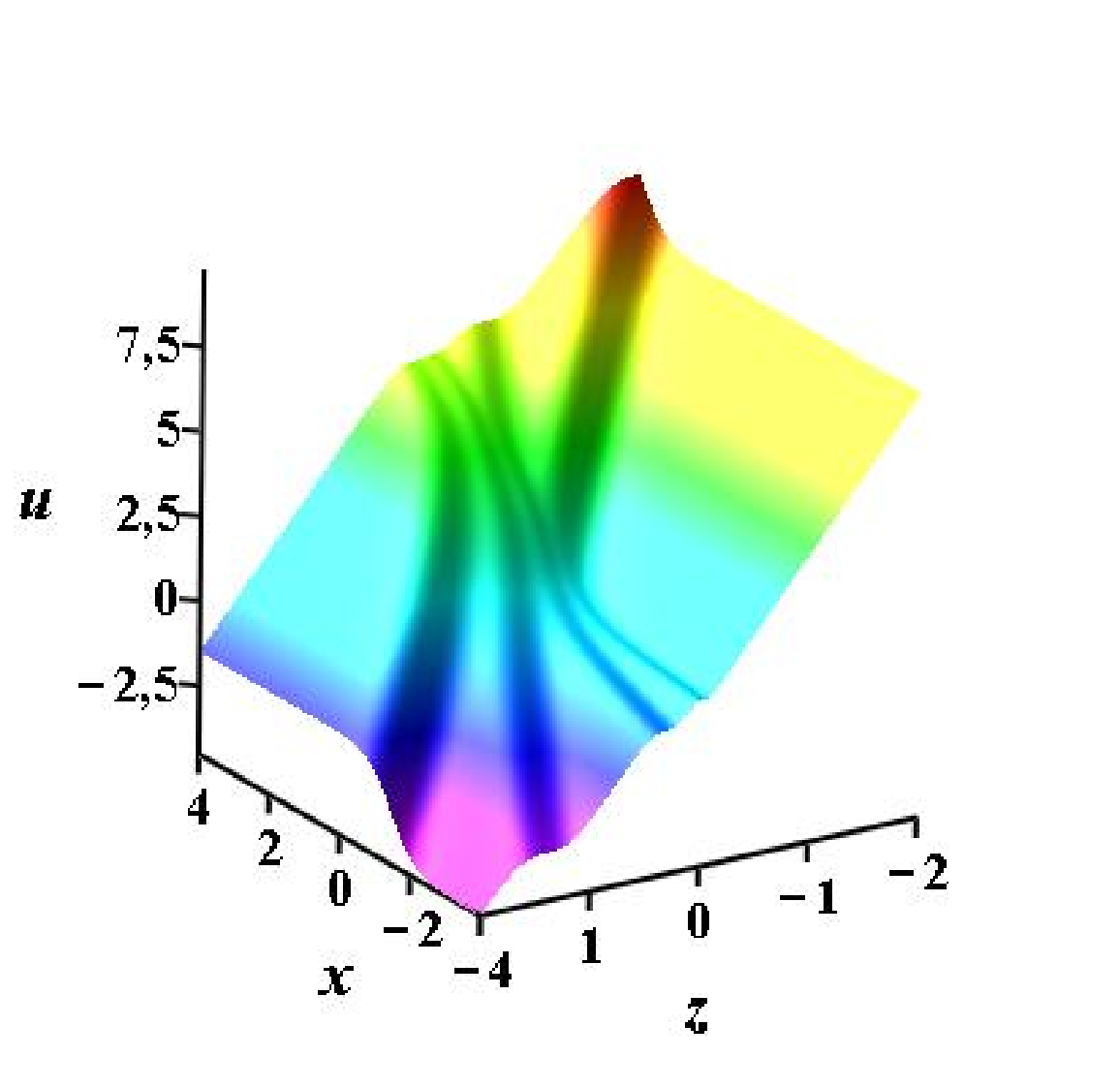}}\hspace{1.5cm}
\subfloat[]{\includegraphics[height=0.34\textwidth]{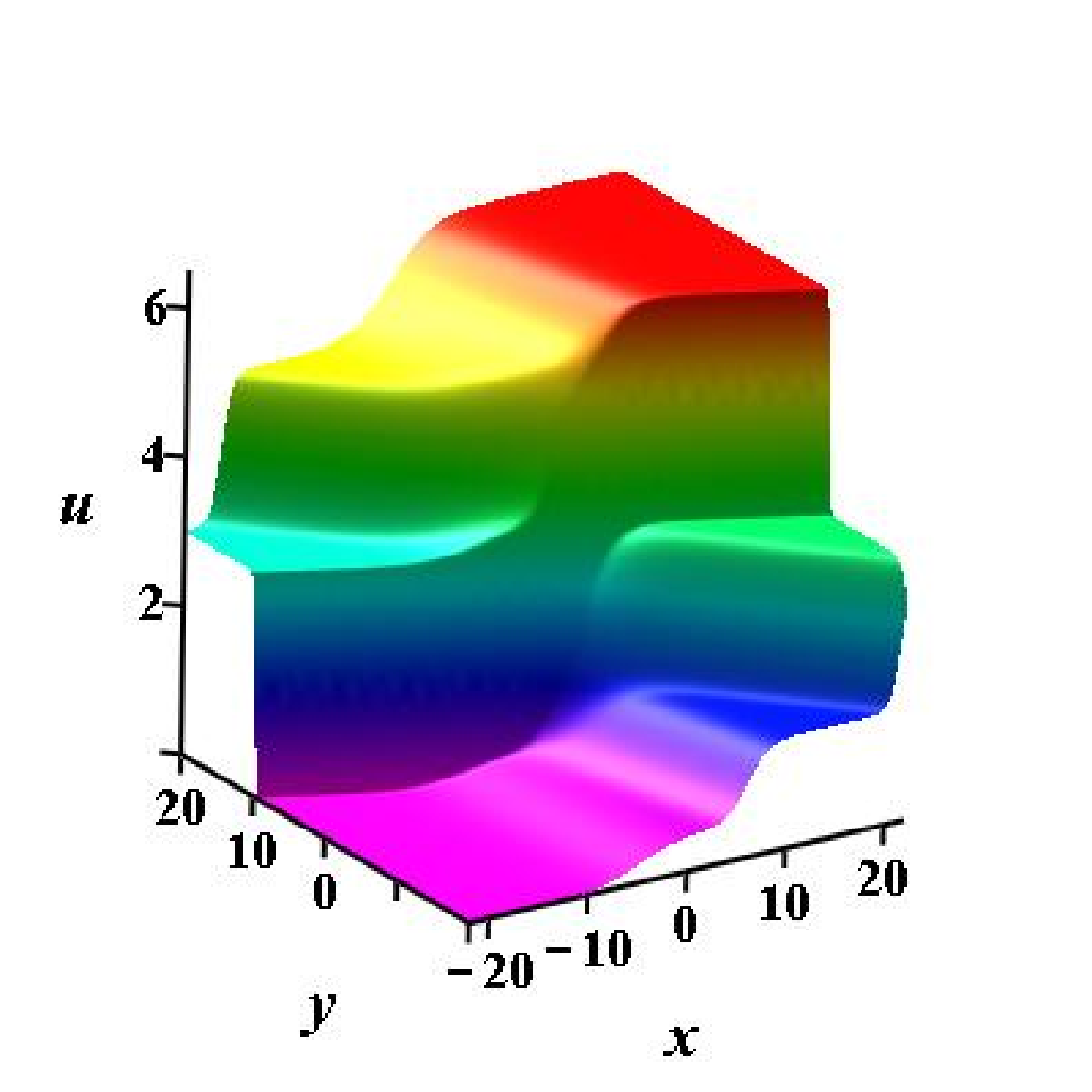}}
\caption{Four-soliton solution (\ref{4SSu}) of the equation (\ref{estevez}) for $\rho=2$, $k_1=1$, $k_2=2$, $k_3=3$, $k_4=\frac{1}{2}$, $\delta_1=1$, $\delta_2=0$, $\delta_3=-1$, $\delta_4=3$ at (a) $y=0$, (b) $z=0$.}
\end{figure}

In the next section, we show that the $(2+1)$-dimensional Est\'{e}vez–Prada equation (\ref{estevez}) possesses an $N$-soliton solution
$u=-\rho^2 z+(\ln f)_x$ for $\rho, u_z \neq 0$.

\section{$N$-soliton solution of the $(2+1)$-dimensional Est\'{e}vez–\\Prada equation}

Let $[N]=\{1,\ldots, N \}$. For every subset $J\subseteq [N]$, define
\begin{equation}\label{nec1}\displaystyle
\theta_J=\sum_{i\in J} \theta_i, \quad B_J=\prod\limits_{\substack{i<j\\ i,j\in J}}A_{ij},
\end{equation}
and
\begin{equation}\label{nec2}
\theta_i=k_i x+\frac{k_i^3}{4}y
+\frac{4\rho^2}{k_i}z+\delta_i,\,\, i=1,\ldots, N,
\qquad
A_{ij}=\frac{(k_i-k_j)^2}{(k_i+k_j)^2},\,\, 1\leq i<j\leq N,
\end{equation}
where $\rho\in \mathbb{R}\setminus \{0\}$, $k_i, \delta_i \in \mathbb{R}$, $k_i\neq 0$, and $k_i+k_j\neq 0$ for $i\neq j$. In addition to that to obtain  a nondegenerate soliton
family, we assume that $k_i\neq k_j$ for $i\neq j$. Define also
\begin{equation}\label{f}
f=\sum_{J\subseteq [N]}B_Je^{\theta_J}=1+\sum\limits_{\substack{J\subseteq [N]\\J\neq \emptyset}}B_Je^{\theta_J}
\end{equation}
and
\begin{equation}\label{gh}
g=\rho\sum_{J\subseteq [N]}(-1)^{|J|}B_Je^{\theta_J}=\rho(1+\sum\limits_{\substack{J\subseteq [N]\\J\neq \emptyset}}(-1)^{|J|}B_Je^{\theta_J}),\quad h=0.
\end{equation}
Note that for an empty set $J$ summation gives $0$ and product gives $1$. Here $|J|$ is the number of elements in $J$. For example, for $N=3$,
$J\in \{\emptyset, \{1\}, \{2\}, \{3\},\{1, 2\}, \{1, 3\}, \{2, 3\}, \{1, 2, 3\} \}$.

\begin{thm}
Under the parameter assumptions stated above, for every positive integer $N$, the tau functions defined by (\ref{f})-(\ref{gh}) satisfy (\ref{Hirotaa})-(\ref{Hirotac}), i.e., the $(2+1)$-dimensional Est\'{e}vez–Prada equation
(\ref{estevez}) possesses an $N$-soliton solution $u=-\rho^2 z+(\ln f)_x$, $\rho\neq 0$, for $f$ given in (\ref{f}) with (\ref{nec1}) and (\ref{nec2}). Moreover, this $N$-soliton solution $u$ is a real and smooth solution on
$\mathbb{R}^3$ and satisfies the $(2+1)$-dimensional Est\'{e}vez–Prada equation
(\ref{estevez}) on
\begin{equation}\label{domain}
D=\{(x,y,z): u_z(x,y,z)\neq 0\}=\{(x,y,z): g(x,y,z)\neq 0\}.
\end{equation}

\end{thm}

\noindent \textbf{Proof.} The proof is based on the work of Xu et al. \cite{Xu}. Firstly, let
\begin{equation}
w=(\ln f)_x,\quad g=\rho v f,\quad h=0.
\end{equation}
Then the last equation of the Hirota bilinear form (\ref{Hirotaa})-(\ref{Hirotac}) of the Est\'{e}vez–Prada equation (\ref{estevez}) becomes
\begin{align}\label{HirotaI}
D_x^2\{g\cdot f\}&=g_{xx}f-2g_xf_x+gf_{xx}\nonumber\\
&=\rho f^2[v_{xx}+2vw_x].
\end{align}
The equation (\ref{Hirotaa}) takes the form
\begin{align}\label{HirotaII}
(D_x^3-4D_y)\{g\cdot f\}&=g_{xxx}f-3g_{xx}f_x+3g_xf_{xx}-gf_{xxx}-4g_yf+4gf_y\nonumber\\
&=\rho f^2[v_{xxx}+6v_xw_x-4v_y].
\end{align}
Finally, from (\ref{Hirotab}) we have
\begin{align}\label{HirotaIII}
(D_xD_z-2\rho^2)\{f\cdot f\}+2g^2&=2(ff_{xz}-f_xf_z-\rho^2f^2+g^2)\nonumber\\
&=2f^2[w_z-\rho^2(1-v^2)].
\end{align}
Now consider the Sylvester equation \cite{Sylvester}
\begin{equation}
KM+MK=rs^T, \quad M_{N\times N}=[M_{ij}], \quad K_{N\times N}=[K_{ij}].
\end{equation}
Here we pick $r=s$, i.e.,
\begin{equation}\label{syleqn}
KM+MK=rr^T.
\end{equation}
Throughout the proof, the superscript $T$ denotes the ordinary transpose without complex conjugation. Set $K=\mathrm{diag}(p_1,\ldots, p_N)$ diagonal constant matrix where $p_i=\frac{k_i}{2}$. For each $i$, choose $\alpha_i\in \mathbb{C}$ satisfying $k_i=\alpha_i^2$, $i=1,\ldots, N$. Note that since
$K=\mathrm{diag}(p_1,\ldots, p_N)$ and so $-K=\mathrm{diag}(-p_1,\ldots, -p_N)$ with $p_i+p_j\neq 0$ we have $\epsilon(K)\cap \epsilon(-K)=\emptyset$ where $\epsilon$ denotes the eigenvalue
set of a matrix. By Proposition 2.1 of \cite{Xu}, the Sylvester equation (\ref{syleqn}) has a unique solution $M$. Additionally, we define
\begin{equation}\label{rvector}
r=(r_1,\ldots, r_N)^T\quad \mathrm{with}\quad r_i=\alpha_ie^{\theta_i/2},\quad i=1,\ldots, N.
\end{equation}
Hence from (\ref{syleqn}) we obtain
\begin{equation}\label{findings1}\displaystyle
M=M^T,\quad M_{ij}=\frac{r_ir_j}{p_i+p_j},\quad p_i+p_j\neq 0\quad  \mathrm{for}\quad  \mathrm{all}\quad  i, j.
\end{equation}
Note that if some $k_i<0$, then the corresponding components $r_i$ become purely imaginary. We still have (\ref{findings1}) in this case.

Let $\displaystyle C=\Big(\frac{1}{p_i+p_j} \Big)^N_{i,j=1}$ and $R=\mathrm{diag}\, (r_1,\ldots, r_N)$. Then $C$ is a Cauchy matrix and $M=RCR$ \cite{Krat}.
By this representation, we evaluate the principal minors of $M$ using the Cauchy determinant formula.

Now define principal minor of the matrix $M=[M_{ij}]$ as $\mathrm{det}\, M_{J,J}$ for each $J\subseteq [N]$. Here $M_{J,J}$ is the submatrix of $M$
derived by keeping the rows and columns indexed by $J$, i.e., for our case
\begin{equation}\displaystyle
M_{J,J}=\Big(\frac{r_ir_j}{p_i+p_j} \Big)_{i,j\in J}.
\end{equation}
If, for instance,
$J=\{1,4 \}$ then $\displaystyle M_{J,J}=\begin{pmatrix}M_{11} & M_{14}\\M_{41} &M_{44} \end{pmatrix}$ which is a matrix of dimension $|J|\times|J|$ given with
the entries of the matrix $M=[M_{ij}]$. Note that $\mathrm{det}\, M_{J,J}=1$ if $J=\emptyset$.

Since $r_i=\alpha_ie^{\theta_i/2}$ and $\alpha_i^2=k_i=2p_i$ we get $r_i^2=\alpha_i^2e^{\theta_i}=2p_ie^{\theta_i}$. From  $\displaystyle M_{J,J}=\Big(\frac{r_ir_j}{p_i+p_j} \Big)_{i,j\in J}$,
we have
\begin{align}\displaystyle
\mathrm{det}\, M_{J,J}&=\prod_{i\in J}r_i\prod_{j\in J}r_j\mathrm{det}\, \Big(\frac{1}{p_i+p_j} \Big)_{i,j\in J}\nonumber\\
&=\prod_{i\in J}r_i^2\mathrm{det}\, \Big(\frac{1}{p_i+p_j} \Big)_{i,j\in J}.
\end{align}
From the Cauchy determinant formula \cite{Krat} and $r_i^2=2p_ie^{\theta_i}$, the above equality becomes
\begin{equation}\displaystyle
\mathrm{det}\, M_{J,J}=\Big(\prod_{i\in J}\frac{r_i^2}{2p_i} \Big) \prod_{\substack{i<j\\ i,j\in J}}\Big(\frac{p_i-p_j}{p_i+p_j} \Big)^2=B_Je^{\theta_J}.
\end{equation}
Note that $\displaystyle \mathrm{det}\,(I+\lambda M)=\sum_{J\subseteq [N]}\lambda^{|J|}\mathrm{det}\, M_{J,J}$. If $J$ is an empty set then the corresponding term in $\mathrm{det}\,(I+\lambda M)$ is $1$.
Because $\displaystyle \mathrm{det}\, M_{J,J}=B_Je^{\theta_J}$, $\lambda=1$ and $\lambda=-1$ give
\begin{equation}\displaystyle
\mathrm{det}\,(I+M)=\sum_{J\subseteq [N]} B_Je^{\theta_J}=f,\quad \mathrm{and}\quad \rho \mathrm{det}\,(I-M)=\rho \sum_{J\subseteq [N]} (-1)^{|J|} B_Je^{\theta_J}=g,
\end{equation}
respectively. Let $A=I+M$. Since $B_J\geq 0$ and the term coming from $J=\emptyset$ is $1$ we have $f\geq 1$. Therefore $\mathrm{det}\, A=f\neq 0$, i.e., $A$ is invertible.

Differentiating (\ref{rvector}) and using
$\theta_i=k_i x+\frac{k_i^3}{4}y
+\frac{4\rho^2}{k_i}z+\delta_i$, we obtain
\begin{equation}
r_x=Kr,\quad r_y=K^3 r,\quad r_z=\rho^2K^{-1} r.
\end{equation}
By taking $x, y, z$ derivatives of the Sylvester equation (\ref{syleqn}) and using the above formulation, we obtain
\begin{equation}
M_x=rr^{T},\quad M_y=K^2rr^T-Krr^TK+rr^TK^2,\quad  M_z=\rho^2 K^{-1}rr^TK^{-1}.
\end{equation}
Recall that $w=(\ln f)_x$, $\displaystyle v=\frac{g}{\rho f}$, and introduce the scalar functions \cite{Xu}
\begin{equation}\label{Sij}
S^{(i,j)}=r^TK^jA^{-1}K^ir,\quad i, j \in \mathbb{Z}.
\end{equation}
Since the matrices $A$ and $K$ are symmetric we get $S^{(i,j)}=S^{(j,i)}$. In addition, by using the Jacobi formula we have
\begin{align}
w=(\ln f)_x=(\ln \mathrm{det}\, A)_x&=\frac{(\mathrm{det}\, A)_x}{\mathrm{det}\, A}\nonumber\\
&=\frac{\mathrm{det}\, A \,\mathrm{tr}(A^{-1}A_x)}{\mathrm{det}\, A}\nonumber\\
&=\mathrm{tr}\,(A^{-1}M_x)\nonumber\\
&=\mathrm{tr}\,(A^{-1} rr^T) \quad \quad (\mathrm{tr}(XY)=\mathrm{tr}(YX))\nonumber\\
&=\mathrm{tr}\,(r^TA^{-1}r) \quad \quad  (r^TA^{-1}r\,\, \mathrm{is}\,\, \mathrm{a}\,\, \mathrm{scalar})     \nonumber\\
&=r^{T}A^{-1}r.
\end{align}
Hence $w=r^{T}A^{-1}r=S^{(0,0)}$ from (\ref{Sij}). Additionally, from the Sylvester equation (\ref{syleqn}) we get
\begin{equation}
KMK^{-1}+MKK^{-1}=rr^TK^{-1}
\end{equation}
so
\begin{equation}
-M=KMK^{-1}-rr^TK^{-1}.
\end{equation}
Therefore,
\begin{align}
I-M&=I+KMK^{-1}-rr^TK^{-1}\nonumber\\
&=KIK^{-1}+KMK^{-1}-rr^TK^{-1}\nonumber\\
&=K(I+M)K^{-1}-rr^TK^{-1}\nonumber\\
&=KAK^{-1}-rr^TK^{-1}\nonumber\\
&=K(A-K^{-1}rr^T)K^{-1}\nonumber\\
&=KA(I-A^{-1}K^{-1}rr^T)K^{-1}.
\end{align}
Recall that $g=\rho \mathrm{det}\, (I-M)$ and so $\displaystyle v=\frac{g}{\rho f}=\frac{\mathrm{det}\, (I-M)}{\mathrm{det}\, A}$. By the relation
$\mathrm{det}\,(I+pq^T)=1+p^Tq$ for $N\times 1$ vectors $p$ and $q$, we have
\begin{equation}
\mathrm{det}\, (I-M)=\mathrm{det}\, A \,\mathrm{det}\, (I-A^{-1}K^{-1}rr^T)=\mathrm{det}A\, (1-r^TA^{-1}K^{-1}r).
\end{equation}
Thus,
\begin{equation}
v=1-r^TA^{-1}K^{-1}r=1-S^{(-1,0)}.
\end{equation}
Write $S^{(-1,0)}=b$ so $v=1-b$. Now take $z$-derivative of $w=r^TA^{-1}r=S^{(0,0)}$. By noting that $r_z=\rho^2K^{-1}r$, $A_z=M_z=\rho^2K^{-1}rr^TK^{-1}$, and
$(A^{-1})_z=-A^{-1}A_zA^{-1}$, we get
\begin{equation}\label{wz}
w_z=\rho^2(2b-b^2)=\rho^2(1-(1-b)^2)=\rho^2(1-v^2).
\end{equation}
Similar to (3.12a), (3.12b), and (2.4) of \cite{Xu} with $t=\frac{y}{4}$ and $s=r$, we derive respectively
\begin{align}
&S_x^{(i,j)}=S^{(i+1,j)}+S^{(i,j+1)}-S^{(i,0)}S^{(0,j)},\label{Sx}\\
&S_y^{(i,j)}=S^{(i+3,j)}+S^{(i,j+3)}-S^{(i,0)}S^{(2,j)}+S^{(i,1)}S^{(1,j)}-S^{(i,2)}S^{(0,j)},\label{Sy}\\
&S^{(i+2,j)}=S^{(i,j+2)}+S^{(i,0)}S^{(1,j)}-S^{(i,1)}S^{(0,j)}.\label{Snoder}
\end{align}
Let us set $c=S^{(-1,1)}$ and $d=S^{(1,0)}$. From (\ref{Sx})-(\ref{Snoder}) and $S^{(i,j)}=S^{(j,i)}$ we obtain
\begin{align}
&w_x=S^{(0,0)}_x=S^{(1,0)}+S^{(0,1)}-S^{(0,0)}S^{(0,0)}=2d-w^2,\label{wx}\\
&v_x=(1-S^{(-1,0)})_x=-c-wv,\label{vx}\\
&S^{(-1,2)}=vd+cw,\label{S(-1,2)}\\
&c_x=S^{(-1,1)}_x=S^{(0,1)}+S^{(-1,2)}-S^{(-1,0)}S^{(0,1)}=2vd+cw,\label{cx}\\
&v_{xx}=2(w^2-2d)v=-2w_xv,\label{vxx}\\
&d_x=S^{(1,0)}_x=S^{(2,0)}+S^{(1,1)}-dw,\label{dx}\\
&v_y=-b_y=-S^{(-1,0)}_y=-vS^{(2,0)}-S^{(-1,3)}-cd+vwd+cw^2.\label{vy}
\end{align}
From (\ref{Snoder}) with $(i,j)=(-1,1)$ we obtain
\begin{equation}
S^{(-1,3)}=vS^{(1,1)}+cd.
\end{equation}
Using this in (\ref{vy}) gives
\begin{equation}\label{newvy}
v_y=-b_y=-vd_x-cw_x.
\end{equation}
Note that from (\ref{wx}) we get $w_{xx}=2d_x-2ww_x$ yielding
\begin{equation}\displaystyle
d_x=\frac{1}{2}w_{xx}+ww_x.
\end{equation}
By using the above equality in (\ref{newvy}) we obtain
\begin{equation}\label{newnewvy}
v_y=-\frac{1}{2}vw_{xx}+v_xw_x.
\end{equation}
In addition to that from (\ref{vxx}) with (\ref{newnewvy}) we get
\begin{equation}\label{II}
v_{xxx}=-2w_{xx}v-2w_xv_x=4v_y-6v_xw_x.
\end{equation}
By (\ref{vxx}), (\ref{II}), and (\ref{wz}), the right hand sides of the equations (\ref{HirotaI}), (\ref{HirotaII}), and (\ref{HirotaIII}) vanish, respectively. Hence the Hirota bilinear form (\ref{Hirotaa})-(\ref{Hirotac}) is satisfied.

On the domain (\ref{domain}) we can also verify that $u=-\rho^2 z+w$ satisfies the $(2+1)$-dimensional Est\'{e}vez–Prada equation (\ref{estevez}). Here we have
\begin{align*}
&u_z=-\rho^2+ w_z=-\rho^2 v^2=-\Big(\frac{g}{f}\Big)^2,\\
&u_x=w_x,\quad u_{xz}=w_{xz}=-2\rho^2 vv_x,\\
&u_{xxz}=-2\rho^2v_x^2-2\rho^2vv_{xx}.
\end{align*}
Therefore,
\begin{align*}\displaystyle
u_{xxz}-\frac{3}{4}\frac{u_{xz}^2}{u_z}+3u_xu_z&=-2\rho^2v_x^2-2\rho^2vv_{xx}+3\rho^2v_x^2-3\rho^2 w_xv^2\\
&=-2\rho^2v_x^2-2\rho^2v(-2w_xv)+3\rho^2v_x^2-3\rho^2 w_xv^2\\
&=\rho^2(v_x^2+v^2w_x).
\end{align*}
Consequently, we obtain
\begin{align}
(u_{xxz}-\frac{3}{4}\frac{u_{xz}^2}{u_z}+3u_xu_z)_x&=\rho^2(2v_xv_{xx}+v^2w_{xx}+2vv_xw_x)\\
&=\rho^2 (w_{xx}v^2-2vv_xw_x)\\
&=-2\rho^2vv_y=u_{yz}.
\end{align}
Hence $u$ satisfies the equation (\ref{estevez}) wherever $u_z\neq 0$.

\noindent \hfill $\Box$

\section{Conclusion}

In this work, a Hirota bilinear form of the
$(2+1)$-dimensional Est\'evez-Prada equation was obtained,
and explicit solutions including one-, two-, three-, and four-soliton
solutions were constructed. These solutions are given for the case when the tau
function $h$ is zero. An explicit $N$-soliton solution formula
for any positive integer $N$ was found using the Sylvester
equation approach of Xu et al. The Cauchy matrix representation helped to
connect the exponential sums with the determinants and enabled us to
verify the Hirota bilinear equations.

We also considered the regularity of the obtained solutions.
For the stated conditions on real parameters, $f\geq 1$, and consequently
$u=-\rho^2z+(\ln f)_x$ is real and smooth solution for all real finite
$(x,y,z)$. But the relation $\displaystyle u_z=-\Big(\frac{g}{f}\Big)^2$ indicates that
$u_z$ is zero at the zeros of $g$. Thus, the solutions satisfy the $(2+1)$-dimensional
Est\'evez-Prada equation wherever $g\neq0$, or equivalently
$u_z\neq0$, so that the term $\displaystyle \frac{u_{xz}^2}{u_z}$ is well defined.
Moreover, the bilinear representation for the $(3+1)$-dimensional generalization of the
Est\'evez-Prada equation was also derived. The present work
focuses on the case $h=0$ for the $(2+1)$-dimensional equation. In future work, we plan to investigate
solution families with $h\neq 0$ for this equation and to construct
multi-soliton solutions of the $(3+1)$-dimensional extension.

\end{document}